\documentclass[aps,prx,reprint,longbibliography,superscriptaddress,nofootinbib,floatfix]{revtex4-2}
\usepackage{amsmath,amssymb,booktabs,graphicx,hyperref}
\begin{document}
\title{Drift and cross-device transfer of a quantum feature map on two 156-qubit processors}
\author{Tomoya Hayata}
\email{hayata@keio.jp}
\affiliation{Department of Physics, Keio University School of Medicine, 4-1-1 Hiyoshi, Kanagawa 223-8521, Japan}
\affiliation{RIKEN Center for Interdisciplinary Theoretical and Mathematical Sciences (iTHEMS), RIKEN, Wako 351-0198, Japan}
\date{\today}

\begin{abstract}
We tested a quantum feature map for handwritten digit recognition on two 156-qubit processors using 20 disordered kicked-Ising circuits and all 70,000 MNIST images. On both devices, a linear classifier was more accurate on the input pixels than on the spin measurements. To probe what digit information survived seven noisy circuit steps, we trained a nonlinear classifier on the measured spins. It recognized about 90\% of held-out digits, within three percentage points of direct measurement after encoding. Thus the noisy spin measurements retained distinctions between digits that the nonlinear readout could recover. We then tested whether the classifier could be reused as the spin responses changed. On each processor, centering the measurements within each batch reduced the accuracy loss due to drift. When transferring the classifier between processors, rescaling the spin responses without digit labels only partly restored accuracy. With 1,000 labeled images from the new processor, joint training with the original data improved accuracy over training on those images alone in both transfer directions.
\end{abstract}

\maketitle

\section{Introduction}
Quantum many-body dynamics can generate correlations that are costly to
calculate on a classical computer. One motivation for quantum machine learning is to use such correlations
as a resource for tasks such as classification, regression, and learning
probability distributions from data~\cite{benedetti2019parameterized}. In classification, a quantum system can encode an input and
transform it into measurable features. The value of these features depends on how well they distinguish
classes on unseen inputs. Even when the quantum dynamics are difficult
to simulate, a classical model may predict the labels accurately
\cite{huang2021data}. A quantum kernel classifier compares pairs of inputs
through the overlap of their encoded states \cite{schuld2019}, as
demonstrated on a superconducting processor \cite{havlicek2019}.
For a large training set, it is attractive to measure each input
separately and reuse the resulting features throughout training.

Quantum reservoir computing offers such a possibility. The natural
dynamics of an interacting spin system can make the response of one
spin depend on inputs at several sites \cite{fujii2017}. Once these
responses have been measured, a classical computer can fit the readout
weights \cite{tran2023hybrid}. Keeping the dynamics fixed avoids repeated
circuit evaluations during optimization and the need to estimate gate
gradients, which can become exponentially small in random parameterized
circuits \cite{mcclean2018barren}. For independent inputs such as images,
a quantum extreme learning machine prepares a fresh state for each input
and applies the same dynamics to all of them. The aim is to transform the
images so that a linear combination of measured observables can distinguish
the classes \cite{mujal2021,innocenti2023}.

How well this works depends on both the dynamics and the observables
available to the readout. Numerical studies of image classification have
examined the effects of the encoding, the spin Hamiltonian, and the
connectivity of the reservoir \cite{hayashi2025xy,delorenzis2025}.
In a numerical study of MNIST classification with periodically driven
spins, the full distribution of computational-basis outcomes supplied
$2^N$ features for $N$ spins \cite{sakurai2022}. Measuring
one local magnetization per spin keeps the feature count linear in $N$.
The challenge is then to resolve differences between images in local
observables after the information has spread over many spins.

Image classification has been demonstrated on superconducting
\cite{wilson2018,zhang2025,chen2025ensemble}, trapped-ion
\cite{johri2021}, neutral-atom \cite{kornjaca2024}, and photonic
\cite{cimini2026gbs} platforms. An experiment on an IBM Eagle
processor classified all ten MNIST digits \cite{park2026mnist}.
Experiments with kicked-Ising dynamics on up to 124 qubits identified
operating conditions that mitigate the concentration of measured features
\cite{dao2026}.
For a fixed circuit on noisy hardware, the accuracy of a classifier
also depends on how many measured examples it can learn from. A small
difference between the responses to two digits may be difficult to
resolve in any one spin. If these differences recur across images, a
readout trained on many examples may still distinguish the digits from
the joint response of the spins. Testing this possibility requires
measuring the training images themselves on the processor.

Here we measured all 70,000 MNIST images \cite{lecun1998} over three
months on two 156-qubit IBM Heron processors, \texttt{ibm\_kawasaki}
and \texttt{ibm\_kobe} (Kawasaki and Kobe). Each processor measured a
different half of the dataset using the same 20 realizations of a
disordered kicked-Ising circuit. This circuit family was previously
used to study the crossover to many-body localization on another Heron
processor, \texttt{ibm\_fez} \cite{hayata2026kicked}. We encoded pairs
of neighboring pixels on 98 spins and measured all 156 spins after seven
steps. The remaining spins, which carried no input initially, allowed us
to test how much digit information could be read out away from the
encoding sites.

We first compared a linear classifier trained on the spin measurements
with one trained on the input pixels. On both processors, the pixels
gave higher accuracy. To determine what information the noisy circuit
outputs retained, we trained a nonlinear readout on those same outputs.
We increased the number of training images while keeping the circuits
and test images fixed. With the largest training set, the readout
recognized about nine in ten digits. Measuring the encoded images
directly, before the spins interacted, gave only slightly higher accuracy.

The time needed to collect the training data raises a second issue.
A random partition allows a classifier to learn from examples measured
both before and after a given test image. A classifier put into use
after training must recognize images measured later, when hardware
noise may have changed the response to the same input.

Processor instabilities can be tracked over time \cite{proctor2020},
and calibrated error models can mitigate readout errors \cite{nation2021}.
In a neutral-atom reservoir experiment, a comparison of measured and
simulated features identified batches for remeasurement
\cite{kornjaca2024}. Another approach is to use the statistics of each
new batch to adjust the recorded features. QuantumNAT standardizes each
qubit output across a batch during training and inference
\cite{wang2022quantumnat}. We tested how far subtracting the batch mean
alone could preserve digit accuracy. On both processors, classifiers
trained and evaluated with batch centering performed better on later
measurements than those using fixed preprocessing.

The same issue arises when a classifier is moved to another processor.
Even after centering, a spin that responded strongly to an input on the
first processor may respond weakly on the second. Work on physical
reservoirs has explored how much retraining such changes require.
An expanded readout partly compensated for drift without labels in an
optoelectronic experiment \cite{pauwels2021drift}. Transfer learning
has also been studied in simulations of a drifting laser reservoir
\cite{bauwens2023drift}, and training on multiple memristor devices
has enabled transfer between devices \cite{zhangtransfer2026}.

We first asked whether a classifier trained on one processor could
recognize digits on the other without new digit labels. Rescaling the
spin responses on the second processor recovered part of the lost
accuracy. Even when we used unlabeled measurements from that processor
during training, accuracy fell short of what we obtained by training
on its labeled images.

We then asked whether the original measurements could still help when
only about 1,000 images had been measured and labeled on the second
processor.
We used these images either to fine-tune the original classifier or to
train a new one jointly with the measurements from the first processor.
In both directions, joint training outperformed training on the
1,000 images alone.

The rest of the paper is organized as follows. Section~\ref{sec:platform}
describes the quantum circuits, image encoding, and evaluation protocols.
Section~\ref{sec:learning} presents the learning curves and compares the
measured features with classical and zero-step controls.
Section~\ref{sec:calibration} tests reuse of the classifier over time and
across processors. Section~\ref{sec:response} examines how the spin
responses depend on the input and how well this dependence agrees
between processors.
Section~\ref{sec:discussion} discusses the implications of our results
and the outlook for quantum feature maps on noisy processors.

\section{Experimental platform and evaluation design}
\label{sec:platform}
\subsection{Encoding and dynamics}
\begin{figure*}[tp]
\includegraphics[width=\textwidth]{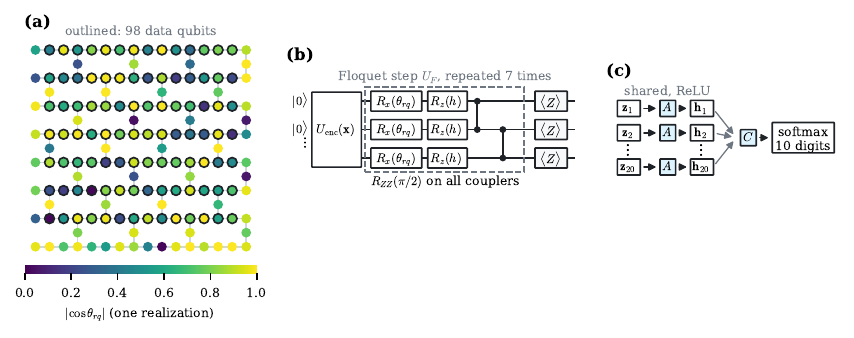}
\caption{Experimental feature map. (a) The 156-qubit heavy-hex layout;
outlined sites are the 98 data qubits. Colors show $|\cos\theta_{rq}|$ for one
of the 20 kick-angle realizations. (b) Encoding followed by seven kicked-Ising
steps. Here $h=1.3$ is the longitudinal rotation angle. The couplings are schematic. (c) Local-$Z$ features from
each realization pass through a shared hidden layer before concatenation
and classification.}
\label{fig:schematic}
\end{figure*}

To follow the information in an image through the circuit, we distinguish
the sites on which we encode pixels from those that can acquire a signal
only during the subsequent evolution (Fig.~\ref{fig:schematic}).

On both processors, we encode the image on the 98 outlined qubits in Fig.~\ref{fig:schematic}(a).
Each image is downsampled to
$14\times14$ pixels, with gray values normalized to $[0,1]$. Each row is divided into disjoint adjacent pairs. Each pair
$(x_q,x'_q)\in[0,1]^2$ is encoded on its assigned qubit $q$ through
\begin{equation}
 |\psi_q\rangle=R_z(\pi x'_q)R_y(\pi x_q/2)|0\rangle .
 \label{eq:encoding}
\end{equation}
We use $R_\alpha(\vartheta)=\exp(-i\vartheta P_\alpha/2)$ for $\alpha=x,y,z$,
with Pauli operators $P_x=X$, $P_y=Y$, and $P_z=Z$. Thus $x_q$ sets the polar angle $\pi x_q/2$ and $x'_q$
sets the relative phase $\pi x'_q$. The encoded state of data qubit $q$
has Bloch components
\begin{equation}
 \mathbf b_q=(\sin\beta_q\cos\varphi_q,\sin\beta_q\sin\varphi_q,\cos\beta_q),
 \label{eq:bloch}
\end{equation}
with $\beta_q=\pi x_q/2$ and
$\varphi_q=\pi x'_q$; the 98 data qubits give 294
components that are known for every image.
The remaining 58 qubits start in $|0\rangle$. The resulting product state
evolves on the full 156-qubit heavy-hex graph for $T=7$ steps of the Floquet operator for realization $r$,
\begin{equation}
 U_F=\prod_{\langle p,q\rangle}R_{ZZ}^{(p,q)}(\pi/2)
       \prod_q R_z^{(q)}(1.3)R_x^{(q)}(\theta_{rq}).
 \label{eq:circuit}
\end{equation}
The product over $\langle p,q\rangle$ runs once over each of the 176 edges
of the processor's heavy-hex layout, with
$R_{ZZ}^{(p,q)}(\vartheta)=\exp(-i\vartheta Z_p Z_q/2)$ acting on the two
qubits joined by that edge. With $\vartheta=\pi/2$, each gate equals
$\exp(-i\pi Z_pZ_q/4)$, a CZ gate up to single-qubit $Z$ rotations, so the
coupling is maximally entangling. In an earlier kicked-Ising experiment, out-of-time-order correlators
showed that information initially localized on one spin spread slowly
under strong disorder \cite{hayata2026kicked}. To examine how far information
about the encoded pixels reaches under these conditions, we chose seven
steps, a representative depth in the late-time regime of that experiment.
For each realization $r=1,\ldots,20$, we draw the kick angles
$\theta_{rq}$ independently at each site, uniformly modulo $2\pi$.
We keep the angles fixed for all seven steps and use the same 20
realizations for every image on both processors.
Figure~\ref{fig:schematic}(a) shows the spatial variation of
$|\cos\theta_{rq}|$ for one realization. In Sec.~\ref{sec:response}~A
we examine how the dependence of each spin on the encoded image
varies with this quantity.

Each logical circuit contains
$7\times176=1,232$ $R_{ZZ}$ gates. We use the 156 local $Z$ expectation
values after readout mitigation. We also recorded the 420 $\langle Z_pZ_q\rangle$ on nearest- and next-nearest-neighbor pairs. We requested 10,000 shots per production circuit with 32 gate-twirling randomizations. The nominal budget includes all randomizations.

Image IDs follow the standard MNIST training set followed by the test set.
IBM Kawasaki processed images 0--34,999 and IBM Kobe images 35,000--69,999.
The production periods were January 17--April 10 and February 4--April 8,
2026, respectively. Thus the main campaign contains
$70,000\times20=1.4\times10^6$ distinct input--realization instances.
This count excludes retries and calibration overhead.
Zero-step controls were acquired for all images on both processors in
separate campaigns. For all images, we grouped the measurements
by the ideal value $\cos(\pi x_q/2)$. On both processors, the measured
and ideal mean $Z$ values differed by less than 0.008 in each bin
(Supplemental Material).

\subsection{Readout and evaluation protocols}

For each of three random partitions per processor, we trained one
linear classifier on the 196 pixel values and another on the 3,120
local spin measurements (156 sites $\times$ 20 circuits). On the same
partitions, we also trained a nonlinear readout of the spin measurements.
This network assigns one score to each digit [Fig.~\ref{fig:schematic}(c)],
\begin{equation}
 \mathbf h_r=\operatorname{ReLU}(A\mathbf z_r+\mathbf c_1),\qquad
 \boldsymbol\ell=C[\mathbf h_1;\ldots;\mathbf h_{20}]+\mathbf c_2 .
 \label{eq:readout}
\end{equation}
Each realization probes the same 156 sites. We therefore apply the
same matrix $A$ and bias $\mathbf c_1$ to all 20 measurement vectors.
Sharing this layer limits the number of trainable parameters
(Supplemental Material, Sec.~S1), while
concatenating its outputs allows $C$ to assign different weights to
each realization. We trained both layers with the circuits held fixed.
We used 64 ReLU units in the shared layer. Accuracy varied by less
than one percentage point between 48 and 128 units (Supplemental
Material, Fig.~S1).

For each random partition, we reserved 3,500 images for validation
and another 3,500 for testing. We increased the training set to 28,000
images in stages, retaining all images from each preceding stage.
We subtracted each feature's training mean and divided by one common
standard deviation of the centered training features. We used the
validation loss for early stopping (Supplemental Material, Sec.~S1). Error bars give
sample standard deviations over three runs on the same hardware records.

\section{Learning curves and classical controls}
\label{sec:learning}

\begin{figure*}[tp]
\includegraphics[width=0.9\textwidth]{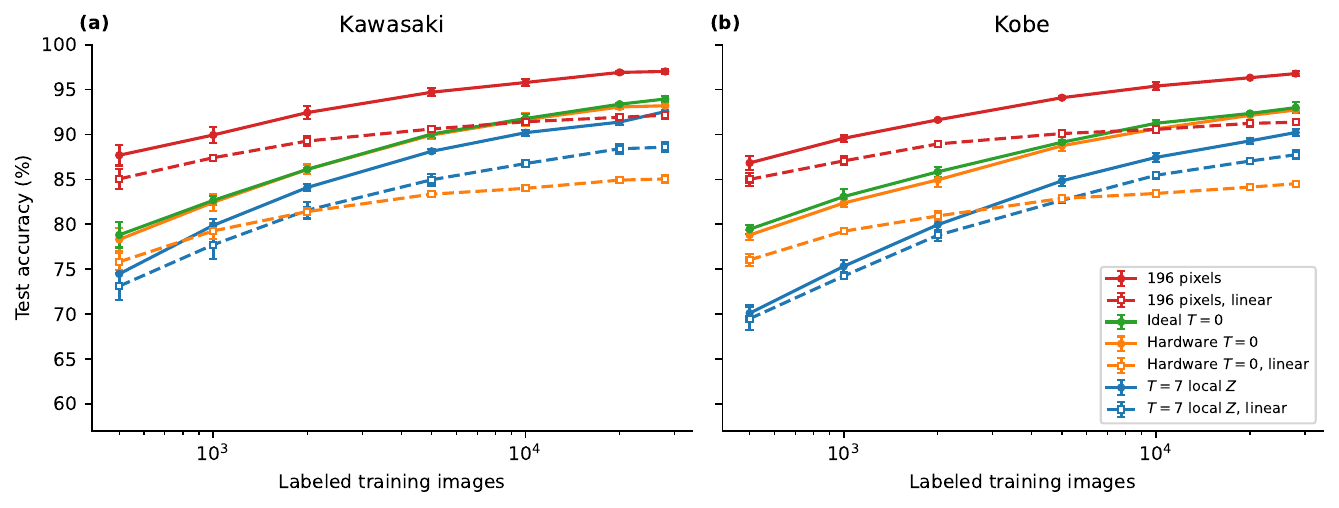}
\caption{Random-split learning curves on (a) Kawasaki and (b) Kobe: test
accuracy versus the number of labeled training images. Solid lines show the
nonlinear readout; dashed lines with open markers show linear classifiers
on the input pixels, the hardware $T=0$ measurements, or the seven-step
local $Z$ measurements.}
\label{fig:learning}
\end{figure*}
We expected the disordered kicked-Ising dynamics to make digits easier
to distinguish with a linear classifier. On both processors, however,
the linear classifier was more accurate on the original pixels than on
the seven-step spin measurements at every training size
(Fig.~\ref{fig:learning}).
The gap narrowed as the training set grew. With 28,000 training
images, the seven-step measurements outperformed both the direct
measurements taken immediately after encoding and the exact $T=0$
expectation values (Supplemental Material, Sec.~S1). The linear
classifier had access to 3,120 features after seven steps and 98
at $T=0$.

The evolution can also change which pixels contribute to a measured
spin. At $T=0$, the local $Z$ expectation depends only on the first
pixel of each pair. A kick can rotate a transverse spin component
that depends on the second pixel into $Z$. To test whether the
seven-step measurements helped predict these phase-encoded pixels,
we combined them with the direct measurements in a linear regression.
Prediction was more accurate when the two records came from the same
image than when we shuffled the seven-step records across images
(Supplemental Material, Sec.~S5).

To probe digit information that the linear classifier missed, we
trained a nonlinear readout on the same seven-step measurements.
Both classifiers became more accurate as the training set grew on
each processor. The advantage of the nonlinear readout was larger
with 28,000 training images than with 2,000. At the largest training
size it recognized about nine in ten test digits on each processor.

With the nonlinear readout, the ordering of the two measurement
protocols reversed. Direct measurements gave slightly higher accuracy
than seven-step measurements on both processors (Table~\ref{tab:learning}).
We also trained the network on the exact values $\cos(\pi x_q/2)$
and on the original pixels. As in the linear comparison, the original
pixels gave the highest accuracy. Hardware and exact $T=0$ values gave
accuracies within one percentage point of each other, so the encoding
and readout preserved nearly all of the digit information available
at $T=0$.

Interactions could leave additional information about the digit in
two-spin correlations. We therefore supplemented the local $Z$
measurements with $ZZ$ correlations between nearest and next-nearest
neighbors. At the largest training size, these correlations gave no
appreciable improvement on either processor (Supplemental Material,
Sec.~S1).

\begin{table}[t]
\caption{Accuracy (\%) of the nonlinear classifier with 28,000 training
images per random partition, mean
$\pm$ sample standard deviation over three runs. The requested shot
budget per image was 200,000 across all circuits at $T=7$. At $T=0$
it was 2,000 on Kawasaki and 10,000 on Kobe.}
\begin{tabular}{lcc}\toprule
Features & Kawasaki & Kobe\\\midrule
$T=7$ local $Z$ & $92.55\pm0.16$ & $90.22\pm0.43$ \\
Hardware $T=0$ & $93.20\pm0.18$ & $92.72\pm0.19$ \\
Ideal $T=0$ & $93.95\pm0.30$ & $92.99\pm0.60$ \\
196 pixels & $97.02\pm0.30$ & $96.78\pm0.29$ \\
\bottomrule
\end{tabular}
\label{tab:learning}
\end{table}

We next examined how classification accuracy depends on the number
of circuits. We randomly selected $R$ of the 20 circuits, used the same
$R$ circuits for all images, and reduced the readout of
Eq.~(\ref{eq:readout}) to $R$ circuit blocks (Supplemental Material,
Fig.~S2). Accuracy rose quickly at small $R$ and changed by less than
one percentage point on both processors between $R=10$ and 20.

At fixed shots per circuit, using more circuits also increases the
number of shots per test image. To assess the value of keeping the
circuit responses distinct at a fixed shot budget, we compared two
ways of using the same 20 records per image
on Kawasaki. A linear readout of their average lost more than ten percentage
points relative to one that weighted the circuits separately
(Supplemental Material, Sec.~S1). Averaging thus discarded distinctions
between kick patterns that helped identify the digit, even though both
classifiers used all the shots.

\section{Reuse over time and across processors}
\label{sec:calibration}
\subsection{Temporal stability}
\label{sec:temporal}

The random partitions in Fig.~\ref{fig:learning} mix images measured
at different times. To test how well a trained classifier recognizes
digits measured later, we used the first 10,000 images acquired on
each processor, training on 9,000 and reserving 1,000 for validation. We then held the classifier weights fixed and evaluated
accuracy on successive blocks of 2,500 images.

If the mean response of a spin drifts, subtracting its training mean
leaves an offset in the measurements of later images. We therefore
trained two classifiers on all 156 spins. One used the same training
means throughout. The other subtracted the mean of each feature within
consecutive batches of 500 images during both training and evaluation.
This procedure requires no digit labels from the new batches.

\begin{figure*}[tp]
\includegraphics[width=0.9\textwidth]{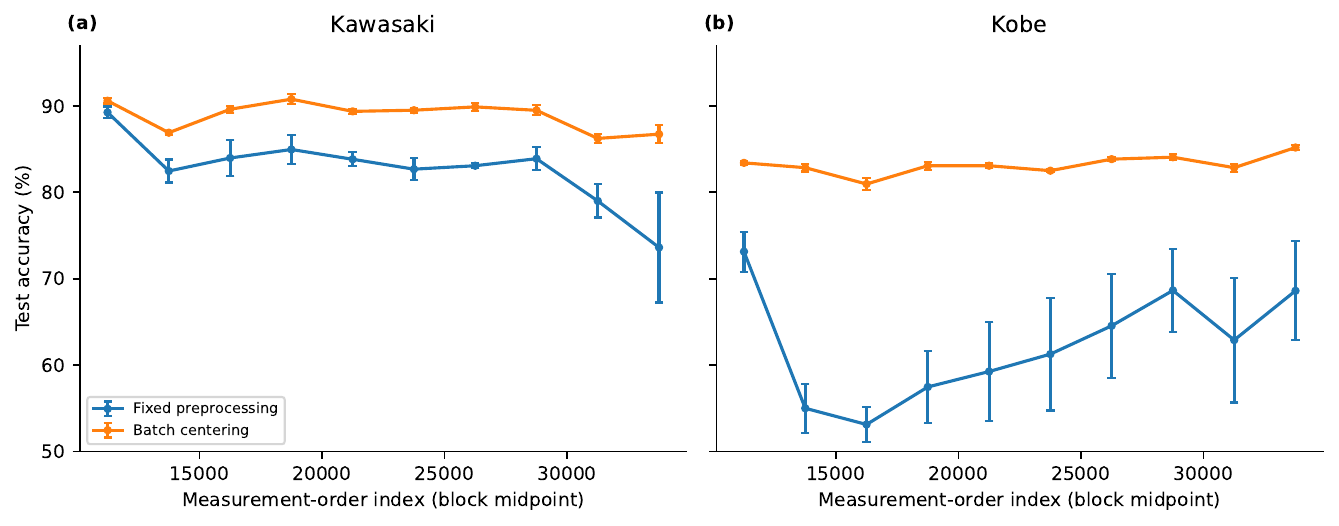}
\caption{Accuracy on later measurements. Each point is the mean accuracy over three
runs on a subsequent 2,500-image block; error bars denote sample standard
deviations.
Each curve follows a classifier fitted with the indicated preprocessing and held fixed thereafter.}
\label{fig:drift}
\end{figure*}

Batch centering improved accuracy in every test block on both processors
(Fig.~\ref{fig:drift}). On Kobe, accuracy fluctuated widely with fixed
preprocessing but remained nearly constant with batch centering.
Mean accuracy changed little across the three batch sizes tested
(Supplemental Material, Sec.~S2).
Even a spin that varies little from image to image can shift the
classifier's output if its mean changes between batches. To test
whether a few such spins accounted for the large improvement on Kobe,
we examined the full records of both processors retrospectively.
We identified qubits whose variation across images barely exceeded
shot noise during part of the campaign (Supplemental Material, Sec.~S2)
and repeated the analysis without them. The qubits flagged from the start
of the campaign did not depend on the details of the criterion.

With fixed preprocessing, exclusion substantially improved average
accuracy on Kobe but had little effect on Kawasaki. With batch centering, exclusion
made little difference on either processor (Supplemental Material,
Table~S1). On Kawasaki, accuracy remained lower in the final two blocks
even after both corrections. Changes in the spin responses beyond
shifts in their means may therefore limit the effectiveness of batch
centering.

\subsection{Cross-device transfer}\label{sec:transfer}

Batch centering allowed us to reuse a classifier on later measurements
from the same processor. We next tested whether it could also recognize
digits measured on another processor. We trained on 90\% of the records
from the first processor (the source) and reserved the rest for early
stopping. On the second processor (the target), we divided the records
in acquisition order into training, validation, and test sets
(70\%, 10\%, and 20\%). The two campaigns differed in both the images
measured and the dates of acquisition.

A new processor would initially provide only a short record. On the
target, we therefore used only the first measurements of the training
period, about 1,100 images in the main comparison, and the same
measurements for every method. We excluded the qubits identified retrospectively in
Sec.~\ref{sec:temporal} on both processors for the reason given below.

\begin{figure*}[tbp]
\includegraphics[width=0.9\textwidth]{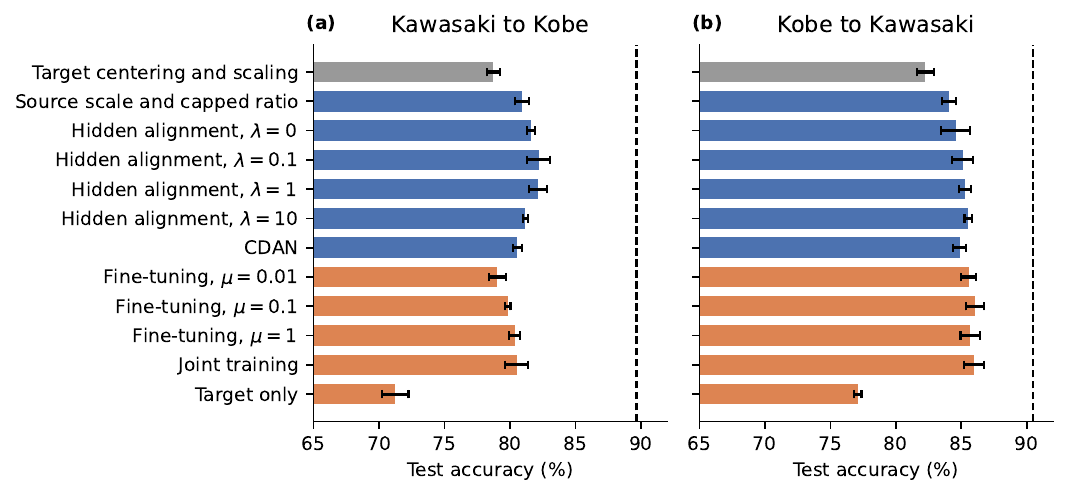}
\caption{Cross-device transfer accuracy (mean $\pm$ sample standard
deviation over three runs). Fine-tuning, joint training, and target-only
training use 100 labeled target images per digit. Flagged qubits
are excluded. Dashed lines show accuracy with the full labeled target
training set.}
\label{fig:transfer}
\end{figure*}

For direct transfer, we centered the target measurements in batches
and divided them by a common standard deviation estimated from these
measurements (target centering and scaling). In both directions, the
transferred classifier fell short of one trained on the full labeled
target training set (dashed lines in Fig.~\ref{fig:transfer}). A
separate test on Kobe also showed a transfer gap at $T=0$, where both
processors had measured the same images (Supplemental Material,
Sec.~S3).

A feature that varies more on the target than on the source can have
a disproportionate influence on the transferred classifier. Keeping
the classifier fixed, we instead used the common source scale and
attenuated only features with greater spread on the target (source scale
and capped ratio, Supplemental Material, Sec.~S3). This recovered
part of the lost accuracy. Excluding the qubits identified in Sec.~\ref{sec:temporal} improved
transfer from Kawasaki to Kobe under both scaling schemes but had
little effect in the reverse direction (Supplemental Material,
Table~S1). One of these qubits varied little on Kawasaki but strongly
on Kobe late in the campaign. The first target measurements used
for rescaling did not capture this change (Supplemental Material,
Sec.~S2).

We then tested whether using unlabeled target measurements during
training could close the remaining gap. Hidden alignment
\cite{sun2016deepcoral} penalizes differences between processors in
the means and covariances of hidden activations, with penalty weight
$\lambda$. A conditional domain-adversarial network (CDAN)
\cite{long2018cdan} trains the classifier to make the processor
harder to identify from its hidden activations and predictions.
Neither approach closed the gap.

We next asked whether the original measurements could help when
these target measurements were also labeled. We labeled the first 50,
100, or 200 images of each digit and used no target validation labels.
We either fine-tuned the source classifier or trained a new classifier
jointly on both datasets. During fine-tuning, $\mu$ controls the
penalty for departures from the source weights \cite{li2018l2sp}.

With 1,000 labeled target images, both methods outperformed training
on those images alone (target only) in both directions
(Fig.~\ref{fig:transfer}). Their accuracy was comparable to that of
the unlabeled methods for transfer to Kobe and slightly higher for
transfer to Kawasaki. With all qubits included, joint training still
outperformed target-only training in both directions, although its
advantage on Kobe was smaller than with the flagged qubits excluded
(Supplemental Material, Table~S2). Across the three label budgets tested
with these qubits excluded, joint training gave the largest gain in
both directions at 50 labeled images per digit (Supplemental Material,
Table~S3).

\section{Input dependence of the measured spins}
\label{sec:response}
Interactions can make a spin sensitive to pixels encoded at other sites.
We examine the spatial extent of this sensitivity and its reproducibility
across processors.

\subsection{Spatial and nonlinear dependence on the input}
For an isolated spin, the final $Z$ expectation is an affine function
of its initial Bloch vector.
Interactions can make its final $Z$ expectation depend on several
sites. To see how, we expand the evolved observable in Pauli strings
\cite{gross2026pauli}. For a fixed, input-independent channel
$\mathcal E_r$ and the encoded product state $\rho(\mathbf x)$, the response is
\begin{equation}
 z_{rq}(\mathbf x)
 =\operatorname{Tr}[\rho(\mathbf x)\mathcal E_r^\dagger(Z_q)]
 =\sum_P c_{rq,P}\prod_j b_{j,P_j}(\mathbf x).
 \label{eq:pauli}
\end{equation}
Here $c_{rq,P}$ is the coefficient of the Pauli string $P$ in
$\mathcal E_r^\dagger(Z_q)$, $b_{j,I}=1$, and the other factors are
the Bloch components in Eq.~(\ref{eq:bloch}). The expectation of each string factorizes because
the spins are initially uncorrelated. A single measured spin can therefore probe products
of inputs on different sites.

In the ideal circuit, the $ZZ$ interactions and the longitudinal field
commute with $Z_q$. In the Heisenberg picture, one Floquet step
therefore maps $Z_q$ to $\cos\theta_{rq}Z_q+\sin\theta_{rq}Y_q$.
Following the $Z_q$ term through all seven steps gives one contribution
$\cos^7\theta_{rq}\,b_{q,Z}$ to the measured response. The $Y_q$ term
can spread through the $ZZ$ interactions in subsequent steps, generating
Pauli strings that involve neighboring sites.

We grouped site--realization pairs by $|\cos\theta_{rq}|$ to compare
spins for which the path that stays on $Z_q$ carries very different
weights. The magnitude of its coefficient is below $2.2\times10^{-4}$
for $|\cos\theta_{rq}|<0.3$ and above $0.47$ for $|\cos\theta_{rq}|>0.9$.
Along other paths, the operator can spread to neighboring sites and
later return to $Z_q$. Suppressing the path that stays on $Z_q$
therefore does not imply a loss of local memory.

We asked how well the surrounding image predicts a spin's response
when $|\cos\theta_{rq}|$ is small. For each data site and
realization, we first fitted the response using only the site's
initial Bloch vector. We then added, as linear terms, the initial
Bloch components of the other data sites within two edges.

We fitted both models by ridge regression on the same 28,000
randomly selected images per processor and evaluated them on the
remaining 7,000. The score $S_{\rm resp}$ measures the fraction of
the observed variance explained on these test images (Supplemental
Material, Sec.~S4).

\begin{figure*}[tp]
\includegraphics[width=0.9\textwidth]{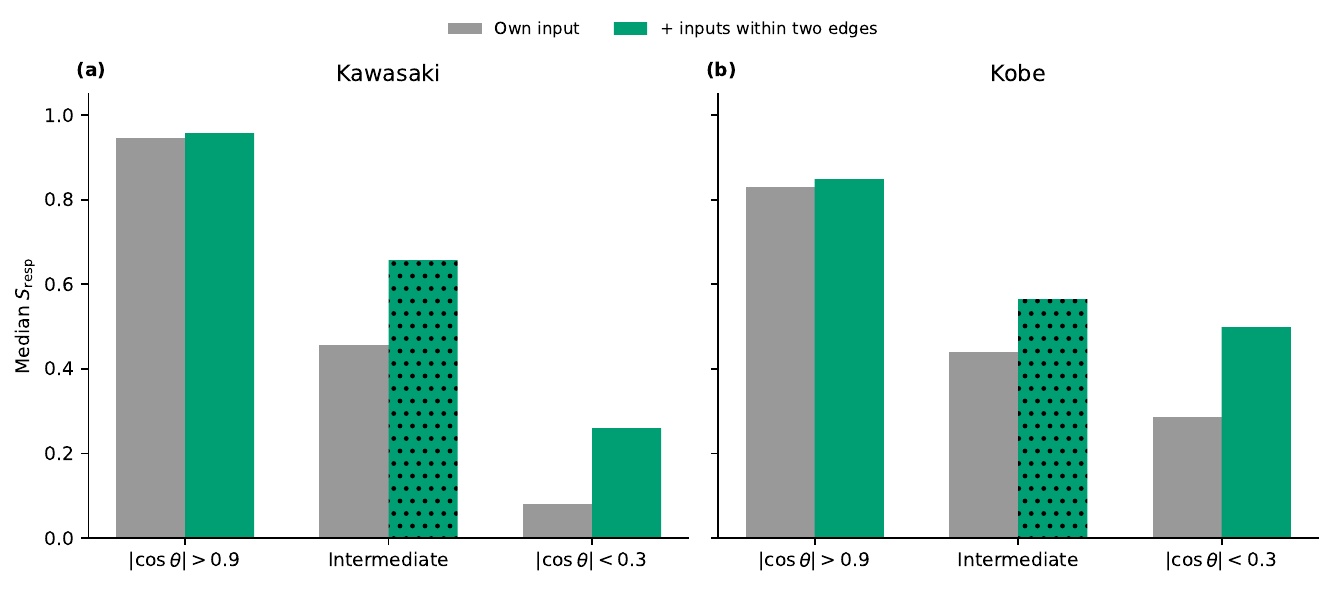}
\caption{Response prediction across kick-angle groups on (a) Kawasaki and
(b) Kobe. The intermediate group covers $0.3\leq|\cos\theta|\leq0.9$.
Bars show the median $S_{\rm resp}$ across site--realization pairs.
The two linear models use the initial Bloch vector at the measured
site alone or the initial Bloch vectors of all data sites within two
edges, including the measured site.}
\label{fig:groups}
\end{figure*}

The gain from including nearby inputs depended on the kick angle
(Fig.~\ref{fig:groups}). For $|\cos\theta|>0.9$, the local Bloch
vector alone explained most of the variation across images, and
nearby inputs added little. In the intermediate group, the local
input explained about half of the variance and prediction improved
when we included nearby inputs. For $|\cos\theta|<0.3$, the local
input alone explained the least variance, yet adding nearby inputs
substantially improved prediction on both processors.
This improvement persisted under other choices of the thresholds
(Supplemental Material, Sec.~S4).

\begin{figure*}[tp]
\includegraphics[width=0.5\textwidth]{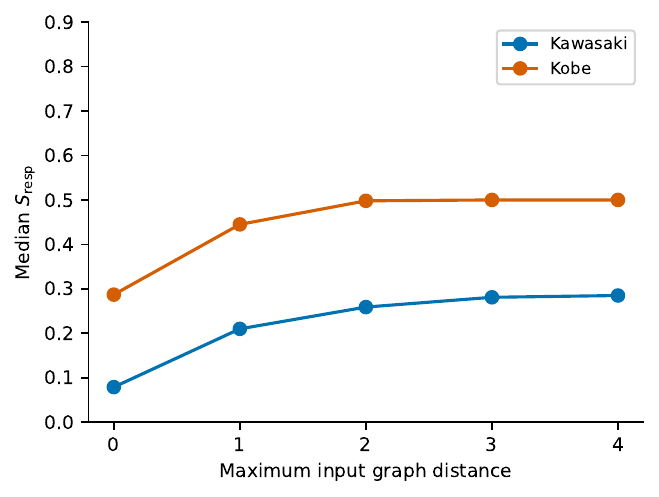}
\caption{Input dependence of the measured spins. Median $S_{\rm resp}$ for
$|\cos\theta|<0.3$ versus input graph distance; distance zero uses only the own-site Bloch vector.}
\label{fig:response}
\end{figure*}

To determine how far this dependence extended, we varied the maximum
distance to the input sites for $|\cos\theta|<0.3$. On both processors,
most of the gain in prediction accuracy came from sites within two
edges (Fig.~\ref{fig:response}). The saturation suggests that the input
dependence accessible to a linear model remains predominantly
short-ranged after seven steps. This behavior is consistent with
the slow spreading of information observed under strong disorder
in the earlier kicked-Ising experiment~\cite{hayata2026kicked}.

Within this two-edge neighborhood, adding quadratic products of the
initial Bloch components further improved prediction (Supplemental
Material, Table~S4). As a local
$Z$ operator evolves into a sum of Pauli strings acting on several
sites, its expectation value can depend on products of Bloch components
at those sites [Eq.~(\ref{eq:pauli})].

\subsection{Digit information on qubits without encoded inputs}
To test whether digit information was also accessible outside the
encoding sites, we trained nonlinear classifiers using only qubits that initially
carried no pixels. On both processors, the 38 qubits adjacent to an
encoding site allowed the classifier to recognize about four in five
digits. Accuracy was much lower on the remaining 20 qubits, each
separated from the nearest encoding site by at least two edges of the
coupling graph [Figs.~\ref{fig:schematic}(a) and~\ref{fig:nondata_device}(a)]. The two groups differ in both
distance and size.

Some of the signal on the non-data sites may also be present in the
data-site measurements. To see what remained after subtracting a
linear prediction, we used the 98 data-site measurements to predict
each non-data spin by ridge regression. A classifier trained on the
differences between the measured and predicted responses of all
58 non-data spins still recognized about two thirds of the test digits on each processor
[Fig.~\ref{fig:nondata_device}(a)].
Digit information thus remained after removing the part of the
non-data responses that a linear model predicted from the data sites.

\subsection{Reproducibility across processors}

Centering and rescaling the measurements left a gap in transfer
accuracy (Sec.~\ref{sec:transfer}). These corrections can compensate
for a change in the offset or scale of a spin response. They cannot
in general compensate for a change in which pixels the spin responds
to. We therefore compared the input dependence of the measured spins
on the two processors. We focus on spins with $|\cos\theta|<0.3$,
for which nearby inputs substantially improved the prediction of
the spin response (Sec.~\ref{sec:response}~A).

The processors measured different images, so we compared their
fitted responses to a common set of inputs. We split each campaign
at random into two halves and fitted a quadratic model to each half.
Comparing the two fits from the same processor gave us a reference
for the variation due to sampling different images.

\begin{figure*}[tp]
\includegraphics[width=0.9\textwidth]{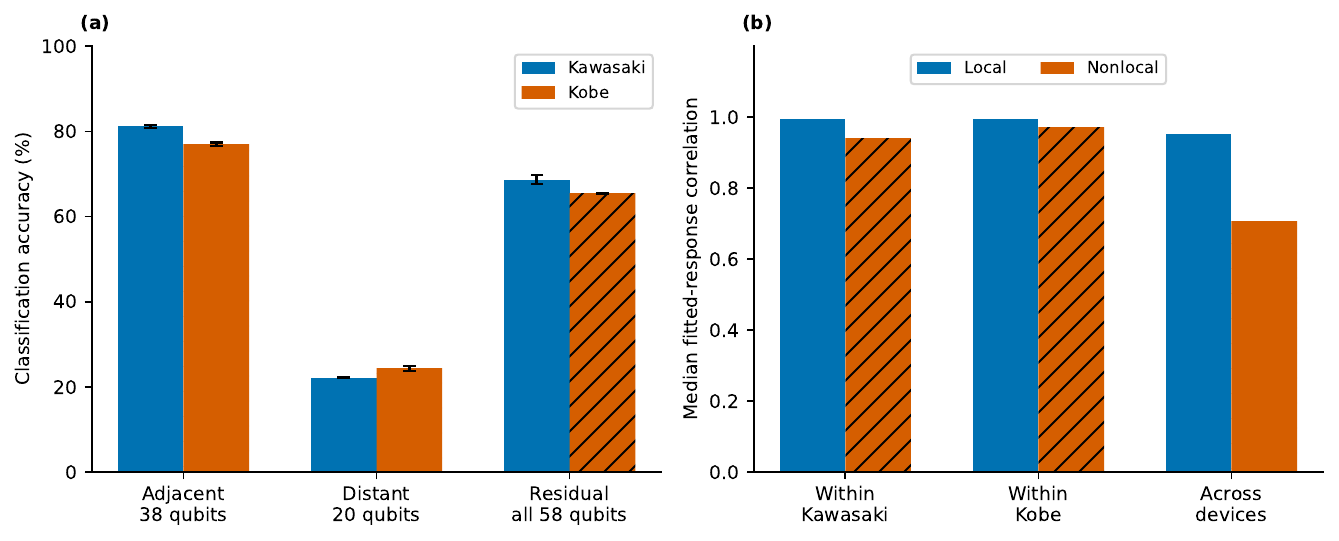}
\caption{(a) Digit accuracy from adjacent and distant non-data sites,
and from the residuals of a ridge regression of all non-data responses
on the data-site measurements. Error bars show sample
standard deviations over three runs.
(b) Median correlations of fitted responses for $|\cos\theta|<0.3$.
Local terms use the full group and nonlocal terms the 148 pairs meeting
the variance criterion in Supplemental Material, Sec.~S7.}
\label{fig:nondata_device}
\end{figure*}

For each site and realization, we separated the fitted response into
terms involving only the local input and terms involving at least
one nearby input. The local responses agreed closely across processors.
For the nonlocal comparison, we selected site--realization pairs
with appreciable nonlocal variation in all four fits (Supplemental
Material, Sec.~S7). These responses agreed closely between halves of
the same campaign but less well across processors
[Fig.~\ref{fig:nondata_device}(b)]. Across five random splits, the
median cross-device correlation was consistently lower for the selected
nonlocal responses than for the local responses (Supplemental
Material, Table~S5). Excluding the qubits identified in
Sec.~\ref{sec:temporal} narrowed this gap but did not eliminate it.
The lower reproducibility of nonlocal responses persisted when we
varied the criteria for selecting site--realization pairs
(Supplemental Material, Sec.~S7).

\section{Discussion and outlook}
\label{sec:discussion}
After seven steps of disordered kicked-Ising evolution, a nonlinear
classifier recognized about nine in ten digits from local spin
measurements. Whether evolution improved classification depended on
the readout. With 28,000 training images, the linear classifier was
more accurate after seven steps than immediately after encoding.
The nonlinear classifier was slightly more accurate on the direct
measurements. Both classifiers performed best on the original pixels.

Local rotations alone could contribute to the linear classifier's
gain by converting phase information into a measurable $Z$ component.
The measured spins were also sensitive to pixels encoded at other
sites. For $|\cos\theta|<0.3$, most of the improvement in predicting
a spin's response came from including inputs within two edges
(Fig.~\ref{fig:response}). Adding quadratic terms in these inputs
improved prediction further. Even spins initialized without pixels
carried substantial digit information.

The usefulness of a measured feature also depends on its stability
over time. Random splits mix acquisition periods and can obscure the
loss of accuracy observed on later images. Centering each batch during
training and inference reduced this loss without new labels. On Kobe,
excluding spins with little variation beyond shot noise improved
accuracy substantially under fixed preprocessing but had little effect
after batch centering. The effectiveness of batch centering may depend
on the mix of digits in each batch.

Across processors, the fitted responses to nearby inputs were less
reproducible than those to a spin's own input
[Fig.~\ref{fig:nondata_device}(b)]. If the classifier relies on these
nonlocal responses, changes in their input dependence could help
explain why rescaling individual features left a gap in transfer
accuracy.

Even when a trained classifier lost accuracy on a second processor,
the measurements used to train it remained useful. In both directions,
joint training gave the largest gain over training on the second
processor alone when the fewest labeled images were available there.
Thus a collection of measurements acquired over several months can
help train a new classifier on another processor while its own
labeled dataset is still small.

An interesting question is whether the spreading of information
that enriches a quantum feature map also makes it more sensitive to
hardware imperfections. Varying the disorder strength and evolution
time would allow us to explore the relation between information
spreading and the reproducibility of quantum features across processors.

\begin{acknowledgments}
This work was based on results obtained from a project, JPNP20017, commissioned by the New Energy and Industrial Technology Development Organization (NEDO).
T.~H. acknowledges support from the RIKEN TRIP initiative (RIKEN Quantum),
the UTokyo Quantum Initiative, JSPS KAKENHI Grant No.~JP24K00630,
and JST COI-NEXT Grant No.~JPMJPF2221.
\end{acknowledgments}
\section*{AI use disclosure}
The author used Claude Opus 5.5 (Anthropic) to help write and check
analysis and plotting code. The author used both Claude and Codex
with GPT-6.3 Astra (OpenAI) to edit the manuscript. The author reviewed all AI-assisted output,
verified the numerical results, and takes full responsibility for the
content of this article.
\section*{Data availability}
The experimental data and circuit parameters supporting this study are available on Zenodo~\cite{hayata2026dataset}.
\section*{Code availability}
The analysis and plotting code used in this study is available on GitHub~\cite{hayata2026code}.
\bibliography{references}
\end{document}


\title{Supplemental Material: Drift and cross-device transfer of a quantum feature map on two 156-qubit processors}
\author{Tomoya Hayata}
\email{hayata@keio.jp}
\affiliation{Department of Physics, Keio University School of Medicine, 4-1-1 Hiyoshi, Kanagawa 223-8521, Japan}
\affiliation{RIKEN Center for Interdisciplinary Theoretical and Mathematical Sciences (iTHEMS), RIKEN, Wako 351-0198, Japan}
\date{\today}
\maketitle

The same spin measurements serve two purposes in this study. We use them
to identify handwritten digits and to determine which parts of the image
each spin responds to. Section~S1 describes the learning
curves and readout controls. Section~S2 identifies qubits that varied little more than shot noise
and shows how excluding them would affect accuracy. Section~S3 covers cross-device evaluation.
Sections~S4--S7 trace what the measured spins respond to: the spatial and polynomial
structure of the responses, the phase-encoded pixels, the non-data qubits, and the
agreement of fitted responses between processors.

\section*{Circuit parameters and acquisition records}
The outlined qubits in Fig.~1(a) of the main text form seven rows of
14 sites. The top row encodes the first two columns of the image,
the next row encodes the next two columns, and so on. Within each
pair of columns, we read the pixel pairs from top to bottom and
assign them to qubits from left to right. The left pixel of each pair
sets the polar angle and the right pixel sets the relative phase.

We generated the kick angles in realization order and, within each
realization, in ascending physical-qubit order. Using NumPy's
\texttt{RandomState(0)}, we drew a $20\times156$ array uniformly on
$[-2\pi,2\pi)$ and added $\pi/2$ to each entry.

We used Runtime Estimator V2 with optimization level zero, trivial
layout, resilience level one, 32 gate-twirling randomizations, and
no dynamical decoupling. For the drift analysis, we estimated the
acquisition order from the timestamps encoded in the IBM job IDs. The nominal seven-step budget was $1.4\times10^{10}$ shots
(200,000 per image) before retries and overhead. Zero-step measurements
used 2,000 shots per image on Kawasaki (January 4--5, 2026) and 10,000
on Kobe (January 27--30, 2026).

For the zero-step check in Sec.~II of the main text, we pooled the
98 data qubits for all 70,000 images on each processor. We grouped
image--qubit pairs into five equal-width bins of the ideal value
$Z=\cos(\pi x_q/2)$ on $[0,1]$. We compared the measured and ideal
means over the same pairs in each bin. The absolute difference was
less than 0.008 in every bin and was largest in the last bin on Kobe (0.9857 measured versus 0.9932 ideal).

\section{Learning curves and classical readouts}
We varied the number of training images while keeping the images used
to judge performance fixed. For each processor and seed (0, 1, 2), we
permuted the 35,000 records and reserved the first 3,500 for testing
and the next 3,500 for validation. Each larger training set included
all the images in the preceding set. Even the smallest point on a
learning curve therefore uses 3,500 validation labels in addition to
the training labels shown on the horizontal axis.

\begin{figure}[h]
\includegraphics[width=0.45\linewidth]{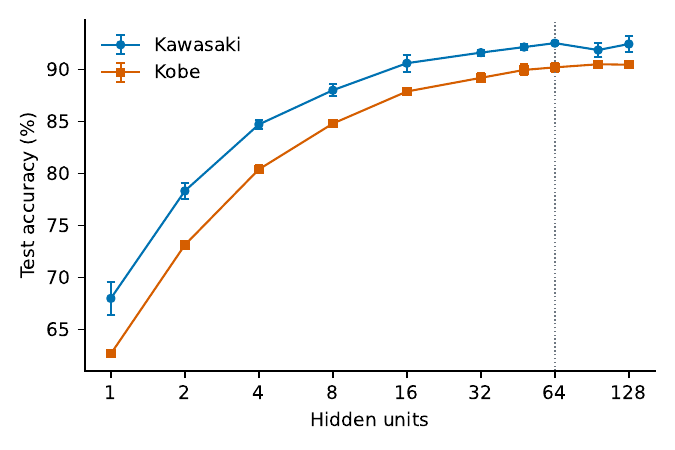}
\caption{Test accuracy versus the number of hidden units with 28,000
training images. Error bars: sample standard deviations over three seeds.
Dotted line: 64 units.}\label{fig:hidden}
\end{figure}

\paragraph{Hidden-layer width.}
We kept all 20 circuits and varied the number of ReLU units in the
shared layer. We used the same three
partitions at 28,000 training images and fitted the feature means and
common scale on the training images. Accuracy rose rapidly up to 16
units and varied by less than one percentage point between 48 and 128
units (Fig.~\ref{fig:hidden}). We chose 64 units within this range.
The scan used the same test images as the learning curves, so it
provides an exploratory comparison of widths.

\begin{figure}[h]
\includegraphics[width=0.85\linewidth]{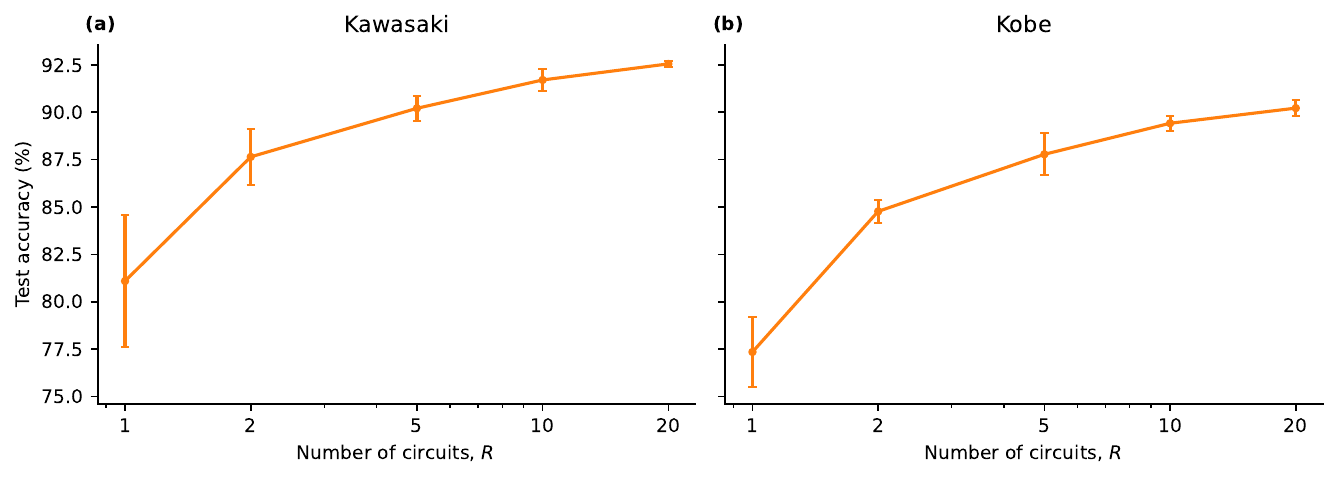}
\caption{Accuracy versus the number $R$ of circuits with
28,000 training images. Error bars: sample standard deviations over three
seeds.}\label{fig:nreal}
\end{figure}

\paragraph{Number of circuit realizations.}
To test how accuracy depends on the number of circuits, we used the
three partitions with 28,000 training images.
For this control we centered each feature and estimated a common scale
from the training images and the $R$ selected circuits only. For each partition we drew
$R=1,2,5,10$, or 20 of the 20 circuits at random and used the same
circuits for all images in training, validation, and testing.
The readout of Eq.~(4) of the main text was reduced to $R$ circuit blocks.
Mean accuracy rose from $81.1\%$ and $77.4\%$ at $R=1$ to $91.7\%$ and
$89.4\%$ at $R=10$ and $92.6\%$ and $90.2\%$ at $R=20$ on Kawasaki and
Kobe (Fig.~\ref{fig:nreal}).

\paragraph{Training.}
For the learning curves in Fig.~2, we minimized cross-entropy with AdamW (learning rate $10^{-3}$,
weight decay $10^{-4}$, batch size 64) for up to 200 epochs, kept the
model with the lowest validation loss, and stopped after 15 epochs
without improvement. Chronological tests repeat training with the evaluation
period fixed.

\paragraph{Readout sizes.}
The seven-step local-$Z$ readout applies dropout with probability 0.2 to the
1,280 concatenated activations and has 22,858 trainable parameters.
The hardware and ideal $T=0$ controls use a $98\to64\to10$
network with 6,986 parameters. The full-pixel control uses a
$196\to64\to10$ network with 13,258 parameters. The nonlinear
classifiers thus differ in parameter count despite sharing the same
hidden-layer width.

\paragraph{Two-point correlations.}
Each circuit also yields 420 nearest- and next-nearest-neighbor $\langle Z_pZ_q\rangle$
values. We appended them to the 156 local $Z$ values of each circuit,
which increases the input of the shared layer from 156 to 576 features,
and repeated the learning curves with the same partitions and
preprocessing. With
28,000 training images the nonlinear readout reached $91.9\pm0.5\%$ on
Kawasaki and $90.2\pm0.6\%$ on Kobe, compared with $92.6\pm0.2\%$ and
$90.2\pm0.4\%$ for local $Z$ alone. The linear classifier reached
$88.0\pm0.5\%$ and $85.4\pm0.7\%$, compared with $88.6\pm0.5\%$ and
$87.7\pm0.5\%$. With 2,000 or fewer training images the correlations
raised the nonlinear accuracy by up to about 1.5 percentage points.
Appending only the 176 nearest-neighbor pairs gave $92.3\pm0.3\%$ and
$90.4\pm0.7\%$ with the nonlinear readout and $88.8\pm0.4\%$ and
$87.0\pm0.8\%$ with the linear classifier at 28,000 training images.
For the nonlinear readout, each mean was within one percentage point
of that for local $Z$ alone.

\paragraph{Linear readout controls.}
To test whether averaging over kick patterns discards digit information,
we trained linear classifiers on the same seven-step Kawasaki measurements,
either averaging each spin over the 20 circuits before a single linear
layer or keeping the circuits distinct. Both used all qubits, early stopping, and the
same 28,000 training and 3,500 test images in each of three random
partitions. As for Fig.~2, we estimated the feature means and a common
scale from the training images of each partition. Mean test accuracy was
$77.9\%$ after averaging and $88.6\%$ when we kept the circuits distinct.

With the same preprocessing, the linear classifier
reached $85.0\%$
on Kawasaki and $84.5\%$ on Kobe on the hardware $T=0$ measurements
and $85.5\%$ and $85.4\%$ on the ideal $T=0$ values, compared with
$88.6\%$ and $87.7\%$ on the seven-step local $Z$ measurements.

\section{Qubits with little variation beyond shot noise}\label{sec:dead}
To diagnose drift retrospectively, we used unlabeled measurements
from the full campaign, including the test period. We assessed batch
centering on later measurements both with and without these qubits.
We also checked how excluding these qubits affected the cross-device
correlations in Sec.~S7.

On Kawasaki the spin responses changed between 16:58 and 17:55 UTC on
March 30, according to the reconstructed execution times. To identify
spins with little detectable variation across images, we divided the
standard deviation of each spin response across images by the binomial
shot noise expected for 10,000 shots. We flagged a qubit in a given
period if this ratio was at most 1.2 in at least 15 of the 20 circuits.
For qubits meeting this criterion, the median ratio across circuits
ranged from 1.02 to 1.15, compared with about 3 across the processor.

On Kawasaki, qubits 13, 14, 15, 30, and 49 met this criterion from the
first measurements in January until the change. After the change, these
qubits no longer met the criterion. In circuits with $|\cos\theta|$ close to one, qubits 30 and 49 then followed
their own encoded amplitudes, whereas qubits 13 and 15 varied
slowly in acquisition order and were not predicted by nearby inputs.
Over the same period, qubits 42, 46, 52, and 58 began to meet the
criterion. In the January zero-step measurements, qubits 30 and 49
followed their encoded amplitudes with correlation 0.999, so their
encoding and readout functioned.

Two additional Kawasaki qubits, 12 and 19, fell short of the 15-circuit
criterion. We included them in the exclusion test because their responses
showed a similar change on March 30. Before the March 30 change they met
the threshold in 12 and 7 circuits, respectively. Afterward their
responses, like those of qubits 13 and 15, varied slowly with acquisition order
and were not predicted by nearby inputs.

On Kobe, qubit 64 met the criterion in the first 20\% of the campaign and
qubits 29, 30, and 38 in the final 20\%, the test period for cross-device transfer.
We varied the ratio threshold between 1.2 and 1.3 and the required
number of circuits from 13 to 17. All qubits that met the criterion
at the beginning of either campaign did so for every threshold choice.
Among those identified later, only Kawasaki qubits 46, 52, and 58 and
Kobe qubit 29 were sensitive to these choices.

In the drift comparison of Table~\ref{tab:exclude}, we removed each
processor's own set of qubits (11 on Kawasaki and four on Kobe). All
transfer results in the main text remove the union of the two sets
from both processors; Table~\ref{tab:exclude} compares them with
results for all qubits. The flagging used only unlabeled measurements,
including the target test period.
With centering batches of 250 or 1000 images
instead of 500, the mean batch-centered drift accuracy changed by at
most 0.2 percentage points on either processor.

\begin{table}[!ht]\centering
\caption{Effect of qubit exclusion on accuracy (\%). Entries give the mean $\pm$ sample standard deviation over three runs. For drift, we averaged the ten blocks in Fig.~3 within each run. Transfer methods follow Table~\ref{tab:xdev}. Exclusion applies during training and evaluation unless noted.}\label{tab:exclude}
\begin{tabular}{lcc}\toprule
Condition & All qubits & Excluded\\\midrule
\multicolumn{3}{l}{\textbf{Drift}}\\
Kawasaki, fixed preprocessing & $82.7\pm1.3$ & $83.1\pm0.2$\\
Kawasaki, batch centering & $88.9\pm0.2$ & $88.96\pm0.02$\\
Kobe, fixed preprocessing & $62.4\pm4.4$ & $77.8\pm1.3$\\
Kobe, batch centering & $83.2\pm0.2$ & $83.4\pm0.3$\\
\midrule\multicolumn{3}{l}{\textbf{Transfer}}\\
Kawasaki$\to$Kobe, target centering and scaling & $70.7\pm1.7$ & $78.7\pm0.5$\\
Kobe$\to$Kawasaki, target centering and scaling & $82.6\pm0.6$ & $82.3\pm0.7$\\
Kawasaki$\to$Kobe, source scale and capped ratio & $74.0\pm1.1$ & $80.9\pm0.5$\\
Kobe$\to$Kawasaki, source scale and capped ratio & $84.1\pm0.5$ & $84.1\pm0.5$\\
Kawasaki$\to$Kobe, target centering and scaling$^{*}$ & --- & $76.1\pm1.2$\\
Kobe$\to$Kawasaki, target centering and scaling$^{*}$ & --- & $80.9\pm0.8$\\
\bottomrule
\multicolumn{3}{l}{$^{*}$Qubits excluded only at evaluation.}
\end{tabular}
\end{table}

The effect of exclusion depended on the preprocessing. With fixed
preprocessing, exclusion substantially improved accuracy on Kobe and
changed it little on Kawasaki. With batch centering, accuracy was nearly
unchanged on both processors. In transfer from Kawasaki to Kobe,
exclusion improved accuracy with both target and source scaling, and
part of the gain remained when the qubits were removed only at
evaluation. The largest mismatch occurred for qubit 46, which varied
little on Kawasaki after March 30. On Kobe its spread in the test
period was several times that in the first target measurements used to
estimate the capped ratio, so the ratio did not attenuate it. After
attenuation, its spread in the test period was about nine times that
on the source, compared with at most about three for any other qubit.
Transfer from Kobe to Kawasaki changed little.

Most of these qubits are endpoints of couplers whose reported two-qubit
gate error equals one in the calibration records of the corresponding
period. Exceptions exist. Qubits 30 and 49 began to vary on Kawasaki
although their flagged couplers remained flagged, qubit 46 has no flagged
coupler, and some endpoints of flagged couplers varied normally. Hourly
calibration records around the Kawasaki change show no change in the
reported parameters of these qubits or their couplers. Coupler 13--14 was
reported as operational about nine hours later. The physical cause
remains open.

\section{Cross-device evaluation}\label{sec:xdev}
We distinguish two uses of the target records. Unlabeled measurements
allow us to estimate changes in the response of each spin. A small set
of labeled images allows us to adjust the classifier.

For each transfer direction, we reserved the final 20\% of the target
records for testing, following a 70\% training period and a 10\%
validation period. The seven-step campaigns used different images and
dates. All methods center each spin response within 500-image batches.
QuantumNAT also divides each output by its batch standard deviation
\cite{wang2022quantumnat}. Our centering step preserves the relative
spread of the features.

\paragraph{Limited target measurements.}
For each $k$, the target measurements consist of the start of the
target training period in acquisition order, extended until every digit
has $k$ images; class labels are used only to define this window. This gives about 600, 1,100, and 2,300 images for
$k=50$, 100, and 200. Except for training on the full target set, all
methods, including those without target labels, use only these target measurements. We centered them in
consecutive batches of about 500 images. Unless stated otherwise, the
union of the flagged qubits of Sec.~S2 is removed on both processors.

\paragraph{Training on the target processor.}
The dashed lines in Fig.~4 show the accuracy obtained by training
both layers from scratch on the full labeled target training set.
We selected the model on the target validation set and used the same
test images for all methods (Table~\ref{tab:xdev}, last row).
Classifiers trained solely on target data used target normalization.

\paragraph{Unlabeled target measurements.}
The first two rows of Table~\ref{tab:xdev} use the same source classifier.
After batch centering, we subtracted each feature's mean over the full
source collection and divided all features by the same standard
deviation $S$, computed across all centered source measurements. For direct transfer we used the
corresponding statistics of the limited target measurements. To attenuate features with
greater spread on the target, we instead transformed each batch-centered
target feature $z$ as
\begin{equation}
 z'=\bigl(z-\bar z^{\mathrm{tgt}}\bigr)
 \min\!\bigl(1,\sigma^{\mathrm{src}}/\sigma^{\mathrm{tgt}}\bigr)/S,
\end{equation}
where $\bar z^{\mathrm{tgt}}$ and $\sigma^{\mathrm{tgt}}$ are estimated
from the limited target measurements and $\sigma^{\mathrm{src}}$ is
the standard deviation of the same feature on the source.
Hidden alignment and adversarial training use this same transformation.

To test whether matching hidden activations improves transfer, we
trained the classifier from scratch with and without an alignment
penalty ($\lambda=0$ for the control). The loss was the source
cross-entropy plus
$\lambda\,[\overline{(\Delta m)^2}+\overline{(\Delta\Sigma)^2}]$, where
$\Delta m$ and $\Delta\Sigma$ are the source--target differences in
the minibatch mean and covariance of $\mathbf h_r$ for each circuit.
For each term we squared the differences entry by entry, then averaged
over all entries and circuits. Target minibatches are drawn from the limited target measurements. We used the source validation loss for early stopping. CDAN adds a
domain discriminator on a randomized multilinear map of the concatenated
hidden activations and the predicted class probabilities, trained through
gradient reversal~\cite{long2018cdan}.

\paragraph{Limited target labels.}
For each $k$, we labeled the first $k$ images of each digit among the
limited target measurements. Fine-tuning updates all source parameters for 500
Adam steps at learning rate $10^{-3}$ with penalty
$\mu\|\mathbf w-\mathbf w^{\mathrm{src}}\|^2$. Joint training starts
from random weights and gives equal weight to 64 source and 64 target
images per minibatch. We used the source validation loss for early stopping in joint training. Fine-tuning and joint training use the source scale
and capped ratios. The target-only model uses target normalization and is
trained on all $10k$ examples with the same schedule as fine-tuning. With
300 or 1000 steps instead of 500, the accuracies of fine-tuning and of the
target-only model changed by at most 0.6 percentage points. Table~\ref{tab:xdev} compares the two qubit selections at $k=100$.
Table~\ref{tab:budgets} shows how accuracy varies with the number
of labeled target images per digit after qubit exclusion.

\begin{table}[h]
\caption{Cross-device transfer accuracy (\%), mean $\pm$ sample standard
deviation over three runs. Both qubit selections use the target
measurement window for $k=100$ except in the last row. Fine-tuning,
joint training, and target-only training use 100 labeled images per
digit in this window. For methods without target labels, changing the
window to $k=50$ or 200 changed mean accuracy by at most one percentage point.}
\label{tab:xdev}
\begin{ruledtabular}
\begin{tabular}{@{}lcccc@{}}
 & \multicolumn{2}{c}{Flagged qubits excluded} & \multicolumn{2}{c}{All qubits} \\
Method & Kawasaki$\to$Kobe & Kobe$\to$Kawasaki & Kawasaki$\to$Kobe & Kobe$\to$Kawasaki \\
\hline
Target centering and scaling & $78.7\pm0.5$ & $82.3\pm0.7$ & $70.7\pm1.7$ & $82.6\pm0.6$\\
Source scale and capped ratio & $80.9\pm0.5$ & $84.1\pm0.5$ & $74.0\pm1.1$ & $84.1\pm0.5$\\
\multicolumn{5}{l}{\textbf{Hidden alignment}}\\
\quad $\lambda=0$ & $81.6\pm0.3$ & $84.6\pm1.1$ & $75.2\pm1.0$ & $85.4\pm0.4$\\
\quad $\lambda=0.1$ & $82.2\pm0.9$ & $85.1\pm0.8$ & $74.7\pm1.5$ & $85.2\pm0.3$\\
\quad $\lambda=1$ & $82.2\pm0.7$ & $85.3\pm0.5$ & $73.7\pm1.5$ & $85.8\pm0.3$\\
\quad $\lambda=10$ & $81.2\pm0.2$ & $85.5\pm0.3$ & $70.6\pm0.8$ & $86.0\pm0.2$\\
\addlinespace[2pt]
CDAN & $80.6\pm0.4$ & $84.9\pm0.5$ & $74.4\pm1.5$ & $85.2\pm0.7$\\
\multicolumn{5}{l}{\textbf{Fine-tuning}}\\
\quad $\mu=0.01$ & $79.0\pm0.7$ & $85.6\pm0.6$ & $75.3\pm1.9$ & $86.7\pm0.2$\\
\quad $\mu=0.1$ & $79.8\pm0.2$ & $86.0\pm0.7$ & $73.6\pm1.5$ & $86.8\pm0.4$\\
\quad $\mu=1$ & $80.3\pm0.4$ & $85.7\pm0.7$ & $73.8\pm1.4$ & $85.8\pm0.8$\\
\addlinespace[2pt]
Joint training & $80.5\pm0.9$ & $86.0\pm0.8$ & $75.1\pm0.8$ & $86.9\pm0.4$\\
Target only & $71.2\pm1.0$ & $77.1\pm0.3$ & $71.4\pm0.9$ & $78.0\pm0.4$\\
\shortstack[l]{Target only, full training set\\(Fig.~4, dashed lines)} & $89.7\pm0.4$ & $90.5\pm0.2$ & $90.1\pm0.3$ & $90.3\pm0.2$\\
\end{tabular}
\end{ruledtabular}
\end{table}

\begin{table}[htbp]
\caption{Classification accuracy (\%) after excluding flagged qubits,
by transfer direction and number $k$ of labeled target images per digit.
Entries give the mean $\pm$ sample standard deviation over three runs.}
\label{tab:budgets}
\centering
\begin{tabular}{@{}lcccccc@{}}
\toprule
& \multicolumn{3}{c}{Kawasaki$\to$Kobe} & \multicolumn{3}{c}{Kobe$\to$Kawasaki} \\
\cmidrule(lr){2-4}\cmidrule(lr){5-7}
Method & $k=50$ & $k=100$ & $k=200$ & $k=50$ & $k=100$ & $k=200$ \\
\midrule
\multicolumn{7}{l}{\textbf{Fine-tuning}} \\
\quad $\mu=0.01$ & $79.1\pm0.4$ & $79.0\pm0.7$ & $79.5\pm0.2$ & $83.6\pm0.5$ & $85.6\pm0.6$ & $87.3\pm0.3$\\
\quad $\mu=0.1$ & $80.2\pm0.6$ & $79.8\pm0.2$ & $80.2\pm0.2$ & $84.9\pm0.6$ & $86.0\pm0.7$ & $87.0\pm0.4$\\
\quad $\mu=1$ & $80.8\pm0.5$ & $80.3\pm0.4$ & $80.7\pm0.6$ & $85.3\pm0.7$ & $85.7\pm0.7$ & $85.8\pm0.4$\\
\addlinespace[2pt]
Joint training & $80.2\pm0.8$ & $80.5\pm0.9$ & $81.8\pm1.0$ & $85.3\pm0.1$ & $86.0\pm0.8$ & $87.4\pm0.2$\\
Target only & $70.4\pm1.0$ & $71.2\pm1.0$ & $74.7\pm0.4$ & $72.8\pm0.9$ & $77.1\pm0.3$ & $81.2\pm0.6$\\
\bottomrule
\end{tabular}
\end{table}

\paragraph{Zero-step transfer.} Both processors measured the same 70,000 images before evolution. We split the original image IDs into consecutive 70/10/20\% fitting, validation, and test sets. Kawasaki fitting and validation IDs therefore did not overlap the Kobe test IDs. We centered the 98 local signals in successive 500-image batches in image ID order and divided by one standard deviation estimated over the fitting images of the training processor. Mean accuracy on Kobe was 87.4\% after training on Kawasaki and 93.8\% after training on Kobe (three runs). The split follows image ID rather than reconstructed execution time, and the devices used different shot budgets. The result shows that a transfer gap was present even before evolution.

\section{Spatial and polynomial structure of measured responses}
We compared two linear models of each spin response in Fig.~5.
The first uses the three initial Bloch components at the measured
site. The second also includes the initial Bloch components of all
other data sites within two edges. For Fig.~6 we varied this radius
from zero to four edges. To test for nonlinear dependence over a fixed
neighborhood, we added all quadratic products, including squares,
to the model with radius two (Table~\ref{tab:response_scores}).

We randomly split each processor's records into 28,000 fitting and
7,000 test images. To reduce the effect of slow drift, we centered
measurements and input Bloch components in consecutive batches of
500 images in acquisition order, separately within each set.
We evaluated responses at data sites where the standard deviation
of the batch-centered initial $Z$ component $b_{q,Z}$ exceeded 0.1
on the fitting images.

\paragraph{Ridge regression.}
For the ridge regressions in Secs.~S4--S7, we minimized the following objective for each output
\[
  \frac{1}{n}\sum_{i=1}^{n}(y_i-\widehat y_i)^2
  +\alpha\|\mathbf w\|_2^2 ,
\]
where $n$ is the number of fitting images, $y_i$ and $\widehat y_i$
are the observed and predicted values, and $\mathbf w$ contains the
regression coefficients.

We estimated predictor means and scales on the fitting images.
For each spin response in Figs.~5 and 6 and Table~\ref{tab:response_scores}, we selected the penalty
$\alpha$ from $\{10^{-4},10^{-3},10^{-2},10^{-1},1\}$ using the last 20\% of
the randomly ordered fitting set.

We refitted each model on all fitting images with the selected penalty.
For each site and realization, let $Z$ denote the batch-centered spin
response and $\widehat Z$ its prediction. We evaluated
\begin{equation}
 S_{\rm resp}=1-\frac{\operatorname{Var}_{\rm test}(Z-\widehat Z)}
 {\operatorname{Var}_{\rm test}(Z)} .
\end{equation}
A constant prediction offset leaves $S_{\rm resp}$ unchanged.
Independent shot noise keeps $S_{\rm resp}$ below one even for a perfect
prediction of the underlying expectation value.

Across five random splits, the standard deviations of the median scores
were at most 0.064 for the $|\cos\theta|<0.3$ group. In every split,
adding nearby inputs increased the median score in this group.
This result persisted when we changed the lower boundary to 0.2 or
0.4 or the threshold on the standard deviation of $b_{q,Z}$ to 0.05
or 0.2. Moving the upper boundary to 0.8 or 0.95 also preserved the
ordering of the two models in the intermediate and high-$|\cos\theta|$
groups.

The fits test how well the inputs predict a measured response.
Correlated pixels can make the coefficients nonunique, and products
of components at the same site do not represent independent Pauli
factors. Hardware drift and input-dependent errors can also violate
the fixed-channel assumption. The fitted coefficients therefore
cannot be identified directly with those of the Pauli expansion.

\begin{table}[h]
\caption{Median held-out response scores $S_{\rm resp}$ for the
$|\cos\theta|<0.3$ group (180 site--realization pairs on Kawasaki and
169 on Kobe). We included data sites where the
batch-centered initial $Z$ component had a standard deviation above 0.1.}
\label{tab:response_scores}
\begin{tabular}{lcc}\toprule
Predictors & Kawasaki & Kobe\\\midrule
Linear, measured site alone & 0.079 & 0.287 \\
Linear, within one edge & 0.210 & 0.445 \\
Linear, within two edges & 0.259 & 0.498 \\
Linear, within four edges & 0.285 & 0.500 \\
Quadratic, within two edges & 0.342 & 0.605 \\
\bottomrule
\end{tabular}
\end{table}

\section{Phase-encoded pixels}
The right pixel of each pair sets a phase that drops out of the direct
$Z$ measurement. Correlations between pixels can still make its
intensity predictable from the left pixels. We therefore kept the
direct measurements in both regressions and varied which seven-step
records we paired with them.

For each processor we paired the direct and seven-step measurements
by image and ordered the pairs by the acquisition time of the seven-step
record. We centered both sets of features in batches of 500 images.
We fitted a ridge regression with $\alpha=1/n$ (Sec.~S4) on the first 70\% of
the images and evaluated it on the last 20\%, leaving the intervening
10\% unused.

We used all 3,120 seven-step features. We first predicted the 98
phase-encoded pixel values from the direct and seven-step measurements
of the same image. We then shuffled the seven-step records across
images separately within the training and test periods and refitted
the regression. Averaged over three shuffles, correct pairing raised
the test $R^2$ by 0.30 on Kawasaki and 0.27 on Kobe. These gains can
reflect sensitivity to phase or additional information about
correlated amplitude pixels.

\section{Readout from non-data qubits}
Of the 58 sites without encoded pixels, 38 share an edge with a data
site and 20 lie farther away. We trained a separate classifier on each
group using all 20 realizations and a shared layer of 64 units
[Fig.~7(a)]. Each of three random partitions contained
28,000 training, 3,500 validation, and 3,500 test images. We centered
the measurements in batches separately within each set and estimated
a common scale from the training images.

To estimate how much of this signal was predictable from the data sites,
we regressed each non-data response on all 98 data-site measurements
within each realization. We fitted the regression on training images with
$\alpha=0.001$ in the ridge objective of Sec.~S4 and trained a classifier on the
residuals from all 58 sites. Regularization can leave linearly predictable
signal in these residuals, so the residual accuracy alone cannot establish
that the two sets of measurements carry independent information.

\section{Comparison of fitted responses across devices}
Two fits trained on different images can disagree even on one processor.
We randomly divided each campaign into halves A and B and split each
half into fitting and test images (80\% and 20\%) before centering the
two sets separately in batches. We fitted the quadratic model of
Sec.~S4 to each half using inputs within two edges of the measured
site. The local response comprises the terms involving only that site's
input. All other terms contribute to the nonlocal response.

We evaluated all four models on the same inputs pooled from both
campaigns, including images used for fitting. For each site and circuit
we correlated the predicted responses across these inputs, separately
for the local and nonlocal terms. We compared halves A and B within
each processor and half A of one processor with half A of the other.

For Fig.~7(b) we pooled the fitting images from all four fits and
applied the site selection of Sec.~S4 to this common sample. We retained
sites where the standard deviation of the batch-centered initial $Z$
component exceeded 0.1. This gave 169 site--realization pairs with
$|\cos\theta|<0.3$ for the local comparison.

For the nonlocal comparison we selected pairs by the variation of the
nonlocal response relative to the local response. Writing the
local and nonlocal contributions as $f_{\rm loc}$ and $f_{\rm nl}$,
we retained a site--realization pair only if the ratio
$\operatorname{Var}(f_{\rm nl})/[\operatorname{Var}(f_{\rm loc})+
\operatorname{Var}(f_{\rm nl})]$ was at least 0.1 in all four fits.
This ratio omits covariance and is a selection statistic, not an orthogonal
variance decomposition. In the split shown in Fig.~7(b), 148 of the 169
pairs passed this additional criterion. The first three rows of
Table~\ref{tab:agreement} use this split. With the same split, excluding
the union of the two sets in Sec.~\ref{sec:dead} raised the median cross-device
correlation for nonlocal responses to 0.825 (124 pairs), still below
the local correlation of 0.963 with the same exclusion.

The median cross-device correlation remained lower for nonlocal than
for local responses when we changed the cutoff on $|\cos\theta|$ from
0.3 to 0.2 or 0.4, or independently varied the threshold on the
standard deviation of $b_{q,Z}$ from 0.1 to 0.05 or 0.2. With a
nonlocal-variance threshold of 0.05 or 0.2 instead of 0.1, the
cross-device nonlocal correlation was 0.72 or 0.62, below the
within-device values.

The last row summarizes the cross-device correlations over five
random splits. The two campaigns differ in acquisition period and image
population as well as processor.

\begin{table}[!ht]\centering
\caption{Median correlations of fitted responses on common inputs (Fig.~7(b)). The last row gives the mean and sample standard deviation over five splits.}\label{tab:agreement}
\begin{tabular}{lrr}\toprule
Comparison & Local & Nonlocal\\\midrule
Kawasaki halves & 0.996 & 0.940\\
Kobe halves & 0.996 & 0.970\\
Across processors & 0.952 & 0.706\\
Across processors, five splits & $0.943\pm0.009$ & $0.707\pm0.008$\\
\bottomrule\end{tabular}
\end{table}

\FloatBarrier
\bibliography{references}